\documentclass[letterpaper,twocolumn,10pt]{article}
\usepackage{usenix-2020-09}
\usepackage{caption}
\usepackage{tikz}
\usepackage{amsmath}
\usepackage{graphicx}
\usepackage{booktabs}
\usepackage{marvosym}
\usepackage{multirow}
\usepackage{xcolor}
\usepackage[normalem]{ulem}
\usepackage{needspace}
\usepackage{array}
\usepackage{makecell}
\usepackage{enumitem}
\usepackage{makecell}

\newcommand{\redcircled}[1]{%
  \raisebox{0.06ex}{%
    \tikz[baseline=(char.base)]{
      \node[
        circle,
        draw=red,
        text=red,
        line width=0.3pt,
        inner sep=-0.15pt,
        minimum size=0.9em,
        font=\scriptsize
      ] (char) {#1};
    }%
  }%
}

\newcommand{\bluecircled}[1]{%
  \raisebox{0.06ex}{%
    \tikz[baseline=(char.base)]{
      \node[
        circle,
        draw=blue,
        text=blue,
        line width=0.3pt,
        inner sep=-0.15pt,
        minimum size=0.9em,
        font=\scriptsize
      ] (char) {#1};
    }%
  }%
}

\begin{document}

\date{}

\title{High-Efficient Deduplication for Cloud-Native AI Container Images}

\author{
{\rm Shupie Lin}\\
Xiamen University\\
linshupei2003@gmail.com
\and
{\rm Zhengzhi Xin}\\
Xiamen University\\
zhengzhi@stu.xmu.edu.cn
\and
{\rm Jingxin Hu}\\
Xiamen University\\
hugeorcyx@gmail.com
\and
{\rm Yuhang Pei}\\
Xiamen University\\
peiyuhang2@gmail.com
\and
{\rm Mingyang Liu}\\
Xiamen University\\
mingyang@stu.xmu.edu.cn
\and
{\rm Congming Gao\textsuperscript{\Letter}}\\
Xiamen University\\
gaocm92@gmail.com
\and
{\rm Jiwu Shu}\\
Tsinghua University\\
shujw@tsinghua.edu.cn
}

\maketitle

\begin{abstract}
Container images are becoming increasingly large and frequently updated, particularly for AI/ML workloads, making storage consumption and startup latency major deployment challenges. On-demand loading reduces startup overhead by fetching only the data actually accessed, while cross-image deduplication reduces storage redundancy. However, existing deduplication approaches can interfere with on-demand loading by introducing runtime lookup overhead, fragmenting remote accesses, and amplifying data and metadata reads, thereby offsetting the benefits of deduplication.

In this work, we present \textsc{SLIDE}, a cross image deduplication system for Nydus style container images. \textsc{SLIDE} clusters similar image regions, preserves locality during remote deduplication, and defers locality violating reuse until data are cached locally. It also uses per image reference bitmaps and paged blob metadata to avoid unnecessary prefetching and metadata reads. We implement \textsc{SLIDE} on Nydus and evaluate it across AI/ML images. Our results show that \textsc{SLIDE} substantially reduces both storage footprint and startup latency while preserving efficient on-demand loading.

\end{abstract}

\section{Introduction}
\begin{figure}[t]
    \centering
    \captionsetup{skip=2pt}
    \includegraphics[width=\columnwidth]{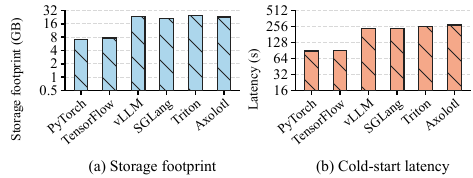}%
    \caption{The storage footprint and startup latency of representative AI/ML OCI images.}
    \label{fig:oci_latency_storage}
    \vspace{-0.1in}
\end{figure}

Container images are widely used to deploy applications on cloud platforms~\cite{merkel2014docker}. 
As applications and their dependencies become more complex, container images continue to grow in size.
General-purpose images such as Nginx are typically hundreds of MB, whereas AI/ML images often reach several to tens of GB. 
As shown in Figure~\ref{fig:oci_latency_storage}, the vLLM image is approximately 23~GB and new versions are released regularly~\cite{vllm-docker}. 
Such large and frequently updated images limit the number of images that a host can retain, reducing image deployment density.
When the requested image is unavailable locally, a cold-start requires pulling the image from the remote registry and launching the container, which can take tens of seconds or hundreds for large AI/ML images. For example, pulling the vLLM image can take 235 seconds.

To mitigate storage overhead and startup latency, prior work commonly employs on-demand loading and deduplication.
First, on-demand loading avoids to fetch an entire image before startup. Since only a small fraction of the image data is typically accessed during startup, approximately 3.3\%--13.0\% on average~\cite{liu2025flacio,harter2016slacker}, on-demand loading fetches only the required data, thereby reducing startup overhead and storage consumption~\cite{Nydus,estargz,thompson2026seekable,li2020dadi,chen2022starlight,brooker2023demand,hardi2018making,zheng2018wharf}.
Second, image deduplication achieves the same goal by retaining only one physical copy of duplicate data and enabling reuse across images within the local host, thus avoiding fetching duplicate image data from remote registry~\cite{Nydus,zheng2018wharf,brooker2023demand}. 
The OCI based image distribution deduplicates primarily at layer granularity (ranging from kilobytes to gigabytes), allowing reuse only when entire layers are identical~\cite{OCI,fan2021gear,zhao2020duphunter}. 
In contrast, Nydus stores independently addressable 4~KB to 1~MB chunks in blobs, allowing Local CAS and ChunkDict to perform chunk level deduplication at runtime and build-time, respectively~\cite{Nydus,CAS,ChunkDict}.

Although these two approaches are technically orthogonal, combining them can inadvertently increase startup latency and storage consumption.
Specifically, Local CAS based deduplication introduces online index lookups into the critical path of on-demand loading, increasing startup latency by up to 4.21$\times$ in our evaluation. Such substantial latency overhead limits its applicability to cloud container environments.
In contrast, ChunkDict based deduplication avoids online index lookups through build-time deduplication at the remote registry. 
However, it distributes an image's data references across more blobs, increasing its \emph{reuse fan-out} that refers to the number of distinct blobs referenced by an image (Problem \#1), and fragmenting originally contiguous logical reads into multiple remote requests (Problem \#2).
Also, because a blob may contain chunks referenced by multiple images, data prefetching and blob-granularity metadata fetching can retrieve data and metadata unnecessary for the current image, causing read amplification and resulting in unexpected and detrimental increases in startup latency and local storage consumption.
Quantitatively, ChunkDict still increases startup latency by 15.5\%--39.7\%, local data footprint by 17.3\%--50.3\%, and local metadata footprint by $6.6$--$20.5\times$ in our evaluation. 
\textbf{Thus, although deduplication reduces image redundancy, it can counterintuitively increase both startup latency and local storage consumption.}

In this work, our goal is to reduce startup latency and storage consumption through deduplication while preserving on-demand loading efficiency.
To this end, we propose \textsc{SLIDE}, a \underline{S}imilarity- and \underline{L}ocality-aware \underline{I}mage \underline{D}eduplication \underline{E}ngine for on-demand loading. 
To remove the online index lookup of Local CAS, \textsc{SLIDE} performs build-time deduplication like ChunkDict, while jointly considering content similarity (addressing Problem \#1) and physical locality (addressing Problem \#2). 
Content similarity concentrates deduplication among highly similar data, preserving deduplication opportunities while limiting reuse fan-out and data scattering across blobs. 
Physical locality further favors contiguous duplicate data within similar data, preventing fine-grained deduplication from fragmenting sequential accesses. 
Together, they preserve efficient on-demand loading while retaining effective cross-image deduplication.

Although similarity-aware deduplication reduces reuse fan-out, a blob referenced by an image may still contain chunks not required by that image, causing inherent data prefetching and blob-granularity metadata reads to retrieve unnecessary data and metadata.
This also leads to additional startup latency and storage consumption.
To further mitigate these residual overheads, \textsc{SLIDE} uses per-image reference bitmaps to avoid prefetching unreferenced chunks and fetches blob metadata in independent pages on demand.
Meanwhile, preserving remote-access locality leaves some short duplicate sequences uneliminated at build-time, reducing deduplication efficiency. 
To recover these benefits, \textsc{SLIDE} defers their deduplication until the corresponding data reach the local host, where redundancy can be reclaimed asynchronously without affecting remote loading\footnote{Reclaiming locality-violating duplicates is more cost-effective than eliminating similarity-violating duplicates, which contribute less redundancy (\S\ref{sec:deployment density}) but require a much larger index.}.
Together, these mechanisms preserve efficient on-demand loading while recovering the storage benefits of cross-image deduplication.

We implement the prototype of \textsc{SLIDE} based on Nydus and evaluate it using four image collections comprising 722 images and six representative AI/ML workloads as the startup applications. The results show that \textsc{SLIDE} enables fine-grained cross-image deduplication while preserving Nydus's on-demand loading performance and avoiding data and metadata amplification. 
Compared with Nydus, \textsc{SLIDE} reduces startup latency and local host storage consumption by up to 42.8\% and 49.8\%, respectively, and increases theoretical image deployment density by $1.64\times$--$3.02\times$.
The contributions are as follows:
\begin{itemize}[noitemsep, topsep=0pt]

\item We quantitatively analyze Local CAS and ChunkDict, revealing that they can introduce online index overhead, remote data-layout fragmentation, and data and metadata read amplification during on-demand loading, despite reducing data redundancy (\S\ref{sec:observations}).

\item We propose a similarity- and locality-aware cross-image deduplication engine (\textsc{SLIDE}) that constrains the scope and reuse pattern of deduplication to preserve efficient remote access, while deferring locality-violating deduplication to the local host (\S\ref{sec:design-principles}).

\item We implement \textsc{SLIDE}, which integrates three build-time and two runtime components, and comprehensively evaluate it across multiple AI/ML image scenarios in terms of startup latency, storage consumption, performance breakdown, and deployment density (\S\ref{sec:slide-design}, \S\ref{sec:evaluation}).
\end{itemize}

\section{Background and Related Works}
\label{sec:background}
\subsection{Container Image Service}
\label{sec:background-image-service}
A container image packages an application together with its runtime dependencies for portable deployment. 
To standardize how such images are organized and distributed, the Open Container Initiative (OCI) defines the image format and distribution model widely adopted by container platforms~\cite{OCI, merkel2014docker}. 
An OCI image consists of multiple ordered, read-only filesystem layers, each recording incremental changes to the underlying filesystem. These images are typically stored in a remote registry~\cite{docker}.
To launch a container, the image service pulls and unpacks missing layers, assembles them into the root filesystem using OverlayFS~\cite{OverlayFS}, and caches the pulled layers locally for subsequent deployments.

To keep image pulling off the startup critical path, cloud platforms can pre-deploy frequent accessed images on a local host in dedicated cold-start clusters that serve burst traffic~\cite{sahraei2023xfaas, shahrad2020serverless}. By pulling and storing images locally before requests arrive, pre-deployment allows containers to start without waiting for remote image pulling. 
However, limited local storage capacity restricts how many images can be pre-deployed on each host. As container images grow larger, fewer images can be retained locally, reducing deployment density and increasing the likelihood that an image is unavailable on the host. In this case, the image must be pulled from the remote registry before startup, introducing tens of seconds of latency and potentially hundreds of seconds for GB-scale AI/ML images (Figure~\ref{fig:oci_latency_storage}).

\subsection{Image Deployment Optimizations}
\label{sec:background-storage}
For deploying density improvement and startup latency reduction, existing image deployment optimizations can be categorized into storage-oriented and loading-oriented techniques.

\subsection{Storage-Oriented Optimizations}
Storage-oriented techniques reduce redundant or unnecessary data through layer reuse, image slimming, compression, and deduplication. Deduplication is discussed in detail in \S\ref{sec:background-deduplication}.

\textbf{Layer Reuse.}
OCI images use layer  (ranging from kilobytes to gigabytes) as the basic unit of storage and reuse within local host. Each layer is content-addressed, allowing identical layers to be shared and reused across images without storing or transferring duplicate copies on the same host or through the same registry~\cite{OCI}. 
However, reuse is limited to entire layers. If two layers differ only partially, their shared content cannot be directly reused across the layer boundary~\cite{zheng2018wharf, zhao2020duphunter, fan2021gear, skourtis2019carving}.

\textbf{Image Slimming.}
Image slimming reduces the storage consumption of an individual image by removing or separating content (e.g., files and components) that is unnecessary during execution~\cite{thalheim2018cntr,docker-slim, madhavapeddy2013unikernels}. 
However, accurately identifying removable content is difficult because runtime dependencies may depend on workload-specific execution paths. 
Removing contents that is unnecessary during profiling but are later accessed can affect application correctness or functionality.

\textbf{Transparent Compression.}
Container image can also be retained in compressed form in local storage and transparently decompressed when accessed by the container. But in this case, decompression is introduced into the data access path, consuming additional CPU resources and potentially increasing read latency. Many systems either do not support retaining compressed data in the local host~\cite{brooker2023demand, estargz, thompson2026seekable} or do not enable this feature by default~\cite{Nydus}.

\subsection{Loading-Oriented Optimizations}
Loading-oriented optimizations aim to improve image loading efficiency during startup, reducing both startup latency and local storage consumption.

\textbf{On-Demand Loading.}
On-demand loading, also called lazy loading, allows a container to start without pulling the complete image. The runtime first obtains metadata to mount the image filesystem and then fetches data from the remote registry on access~\cite{chen2022starlight,Nydus,estargz,thompson2026seekable, hardi2018making, blomer2011cernvm}. 
This approach exploits the fact that only a small fraction of image data is accessed during startup (e.g., approximately 3.3\%--13.0\% on average~\cite{liu2025flacio,harter2016slacker}).
Existing systems organize image data and metadata separately for on-demand loading~\cite{estargz,thompson2026seekable,Nydus}. 
eStargz embeds a table of contents (TOC) to locate files in compressed layers, while SOCI uses a separate z-index table of contents (zTOC) to locate data in OCI layers. Nydus stores filesystem metadata in a bootstrap and divides file data into addressable chunks in blobs, with blob metadata for locating and decoding chunks. These systems use metadata to locate required data, fetch it remotely, and cache it on the local host.

\textbf{Expanded Prefetch.}
On-demand loading at fine-granularity can generate frequent remote requests when consecutive chunks are pulled individually. 
Systems such as Nydus and CRFS employ expanded prefetch to amortize remote request overhead~\cite{Nydus,CRFS}. On a local host miss, the runtime expands the requested range to include subsequent physically contiguous data and pulls them in a larger remote request. This hides loading latency by prefetching data near the current access location in anticipation of future accesses, but may fetch unnecessary data.

\textbf{Hot-Data Prefetching.}
This approach identifies hot image data needed during startup and fetches it in advance to reduce runtime misses. 
eStargz and Nydus use workload traces to co-locate startup-critical data for efficient prefetching, while FlacIO packages traced hot data into a separate runtime image~\cite{estargz,Nydus,liu2025flacio,chen2022starlight}. DADI instead preserves the original image layout and prefetches data by replaying historical block-I/O traces~\cite{li2020dadi}. Combined with on-demand loading, hot-data prefetching allows a host to pre-deploy startup data while fetching the remaining data on demand, reducing startup latency and initial storage footprint. However, it relies on workload traces, and its effectiveness depends on how well historical traces predict future accesses.

\subsection{Data Deduplication}
\label{sec:background-deduplication}

Image deduplication reduces storage consumption by identifying and reusing identical content within local host~\cite{paulo2014survey}. When identical data are already available on the local host, multiple images can reuse them instead of loading and storing separate copies, thereby reducing storage consumption and startup latency. 
This benefit is complementary to image slimming, compression, and on-demand loading.
Conventional OCI images deduplicate at layer granularity and thus require entire layers to be identical~\cite{zheng2018wharf}. In contrast, chunk-level deduplication identifies duplicate data across layers and exposes finer grained reuse opportunities~\cite{xia2016comprehensive}. AWS Lambda demonstrates that cross image chunk-level deduplication can substantially reduce image storage consumption~\cite{brooker2023demand}. However, it relies on specialized content addressed chunk storage and caching infrastructure. We instead focus on cross-image deduplication in Nydus style, a more general blob-based image systems.

\begin{figure}[t]
    \centering
    \captionsetup{skip=2pt}
    \includegraphics[width=\columnwidth]{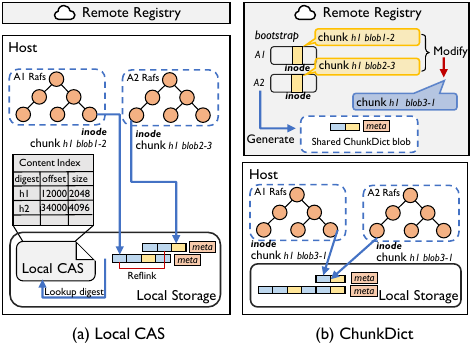}%
    \caption{The architectures of Local CAS and ChunkDict.}
    \label{fig:background}
    \vspace{-0.1in}
\end{figure}

Nydus stores filesystem metadata in a bootstrap, which maps logical file data to addressable chunks in blobs, while blob metadata records information such as the offset, compressed size, and digest of each chunk~\cite{Nydus}.
When reading a file, the runtime first uses the bootstrap to identify the target blob and chunk and then consults the blob metadata to locate and decode the corresponding data range.
This separation of metadata and data provides a basis for chunk-level deduplication.
Based on this organization, we examine two representative chunk-level deduplication approaches from the Nydus project: Local CAS (Content-Addressable Storage)~\cite{CAS} and ChunkDict~\cite{ChunkDict}, which perform runtime and build-time deduplication, respectively, as shown in Figure ~\ref{fig:background}.

\textbf{Local CAS:}
As shown in Figure~\ref{fig:background}(a), during container execution, the host maintains a content index that maps chunk digests to locations in local storage~\cite{quinlan2002venti}. 
When a container accesses a chunk, Local CAS uses its digest to query the location of that chunk.
If the chunk already exists on the local host, CAS reads the cached copy directly without pulling the chunk from the remote registry. Local CAS can therefore eliminate duplicate data generated during on-demand loading without changing the remote image layout.

The subsequent reuse mechanism depends on the reflink capability of the underlying filesystem.
Without chunk-level reflink (a filesystem-level copy-on-write sharing mechanism) support (e.g., ext4), Local CAS must copy the duplicate chunk, increasing local storage footprint.
With reflink support (e.g., XFS~\cite{XFSFilesystem}), Local CAS can reference the chunk, thereby reducing local storage consumption through physical data reuse.
However, it must store the index in the local host and perform index lookups on the critical path of on-demand loading.

\textbf{ChunkDict:}
As shown in Figure~\ref{fig:background}(b), during image construction, the remote registry identifies and extracts duplicated chunks from existing Nydus images to build a chunk dictionary, recording their content digests and locations.
When building a new image, its duplicate chunks are not stored. 
Instead, the system updates the mappings in the bootstrap to reference the identical chunks in the ChunkDict blob. The resulting image is then stored in the remote registry.
At runtime, chunks are accessed according to these bootstrap mappings and reused directly if already stored locally.
Because reuse relationships are established at build-time, ChunkDict avoids global content-index lookups on the read path but may redirect originally colocated chunks to different blobs, changing the image's data layout.

\section{Observations}
\label{sec:observations}
Cross-image deduplication can reduce local storage consumption and increase deployment density, but in on-demand loading systems, it may change the physical placement of image data and affect remote loading. Specifically, fine-grained deduplication may scatter contiguous data across remote locations, increasing remote requests and unnecessary data and metadata fetching, leading to data and metadata amplification. Therefore, it is important to quantify how cross-image deduplication interacts with on-demand loading and whether its benefits translate into higher deployment density and lower startup latency in practice.

\textbf{\textit{Experimental Setup.}}
We use Nydus as the baseline and evaluate Local CAS and ChunkDict, both implemented within Nydus to eliminate redundancy. We first describe their setups, followed by observations for Local CAS (Observations 1–2) and ChunkDict (Observations 3–4), respectively.

\textbf{(1) Local CAS Setup:}
We vary the PyTorch chunk size from 1~MB to 4~KB and measure its impact on end-to-end startup latency (from container startup to the start of model loading) and local storage consumption under two settings.
First, for the cold-start setting, we clear the local host storage before each experiment to ensure that no image data are cached locally. Under this setting, we compare Nydus without deduplication (Nydus) and with Local CAS (CAS) to quantify the runtime index-lookup overhead without the benefit of previously cached data.
Second, for the pre-deployed setting, we pre-deploy an older PyTorch version on the local host before starting the target image to evaluate the benefits of reusing locally cached duplicate data. We denote Nydus without deduplication and with Local CAS under this setting as Nydus-P and CAS-P, respectively. To further isolate the benefit of filesystem reflink, we evaluate CAS-P on XFS with reflink enabled and repeat the experiment on ext4 without reflink, denoted CAS-P-w/o-R.

\textbf{(2) ChunkDict Setup:}
We collect 30 widely used AI/ML images from public registries, including Docker Hub, AWS Public ECR, NVIDIA NGC, and GHCR, and perform build-time cross-image deduplication using 4~KB chunks.
We focus on the cold-start setting, where the local host storage is cleared before each experiment to ensure that no image data are cached locally. 
This setting allows us to isolate the remote-access overhead introduced by ChunkDict without the benefits of local data reuse in the pre-deployed setting. We evaluate six representative images, including PyTorch, TensorFlow, vLLM, SGLang, Triton, and Axolotl, covering deep-learning frameworks, LLM inference, and model fine-tuning. We compare Nydus without deduplication against ChunkDict in terms of cold-start latency and local storage consumption.
To further investigate the additional overhead introduced by ChunkDict, we trace read requests through FUSE~\cite{vangoor2017fuse} during cold-start and break down request processing into \emph{pre-transfer} (including HTTP Range request construction and dispatch, connection establishment, and response waiting), \emph{data transfer}, \emph{decoding}, and \emph{other overhead}. We aggregate the time spent in each stage and compare the overhead before and after deduplication.

\begin{figure}[t]
    \centering
    \captionsetup{skip=2pt}
    \includegraphics[width=0.96\columnwidth]{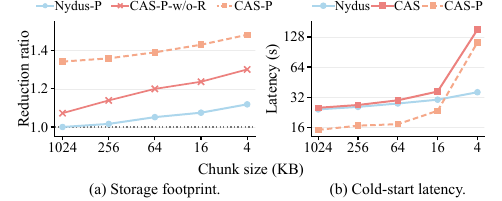}%
    \caption{Impact of chunk size on Local CAS storage reduction and cold-start latency for PyTorch. \textit{The reduction ratio is normalized to Nydus-P at 1~MB.``-P'' denotes pre-deployment of another image version, and CAS-P-w/o-R disables reflink to isolate its host-side benefit.}}
    \label{fig:motivation-local-cas}
    \vspace{-0.1in}
\end{figure}

\textbf{Observation 1: Finer-grained chunking reduces storage consumption on the local host.}
Figure~\ref{fig:motivation-local-cas}(a) shows that the reduction ratio increases as the chunk size decreases across all schemes under the pre-deployed setting.
Nydus-P benefits primarily from finer-grained loading, which avoids fetching unaccessed data and increases the reduction ratio from $1.00\times$ to $1.12\times$.
CAS-P further benefits from fine-grained deduplication, as smaller chunks expose more opportunities to reuse locally available duplicate data.
However, without reflink, CAS-P-w/o-R must copy duplicate chunks rather than share their physical storage, limiting its reduction ratio to $1.30\times$.
In contrast, CAS-P leverages reflink to enable physical data sharing, further increasing the reduction ratio to $1.48\times$.

\textbf{Observation 2: Runtime deduplication places online index lookup on the critical path of on-demand loading, increasing startup latency.}
Figure~\ref{fig:motivation-local-cas}(b) compares the startup latency of Nydus, Local CAS, and CAS-P.
For Local CAS, no PyTorch image is pre-deployed, allowing us to isolate online index lookup overhead under the cold-start setting.

At 64~KB, Local CAS increases cold-start latency by 7.6\% over Nydus, with the overhead growing sharply as chunk size decreases.
At 4~KB, its latency reaches $4.21\times$ that of Nydus, with online index lookups accounting for 76.2\% of the total latency.
This is because finer-grained chunking requires more index lookups, eventually outweighing the benefits of data reuse.
With an older PyTorch version pre-deployed, CAS-P exhibits a similar trend but achieves lower startup latency than Local CAS by reusing locally available duplicate chunks, reducing remote requests.
Nevertheless, at 4~KB, CAS-P remains slower than Nydus, as lookup overhead outweighs the savings from fewer remote requests.

\begin{figure}[t]
    \centering
    \captionsetup{skip=2pt}
    \includegraphics[width=\columnwidth]{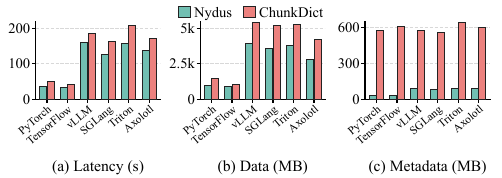}%
    \caption{The cold-start latency and footprints of Nydus and ChunkDict with an initially empty local storage.}
    \label{fig:motivation-ChunkDict}
    \vspace{-0.1in}
\end{figure}

\begin{figure}[t]
    \centering
    \captionsetup{skip=2pt}
    \includegraphics[width=0.95\columnwidth]{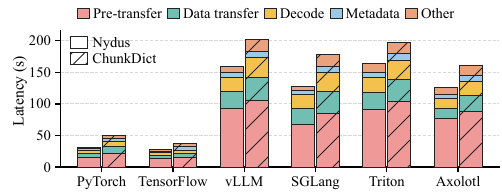}%
    \caption{Breakdown of cold-start latency for Nydus and ChunkDict across six AI/ML workloads.}
    \label{fig:motivation-latency-breakdown}
    \vspace{-0.1in}
\end{figure}

\textbf{Observation 3: Build-time cross-image deduplication increases the local host storage consumption.}
Figures~\ref{fig:motivation-ChunkDict}(b) and (c) show that ChunkDict increases the local data footprint by 17.3--50.3\% and the metadata footprint to $6.6$--$20.5\times$ that of Nydus.
This counterintuitive result arises because fine-grained cross-image deduplication scatters an image's data references across more blobs, increasing its \emph{reuse fan-out} (\textbf{Problem \#1}).
Specifically, first, an image may reference chunks from multiple blobs while requiring only a subset of chunks within each blob.
Consequently, expanded prefetching may retrieve unreferenced chunks that must still be transferred, decoded, and stored locally, increasing both data-transfer overhead (Figure~\ref{fig:motivation-latency-breakdown}) and local storage consumption.
Second, because Nydus fetches metadata at blob granularity, accessing even a single chunk requires fetching the entire blob's metadata.
As reuse fan-out increases, more blob metadata must be fetched, amplifying metadata overhead.
Our measurements show that the number of blobs referenced during startup increases to $3.5\times$--$13.0\times$ that of Nydus, resulting in substantial data and metadata amplification.

\textbf{Observation 4: Build-time deduplication fragments image data layouts, increasing startup latency.}
Figure~\ref{fig:motivation-ChunkDict}(a) reveals a counterintuitive result as well. 
Although ChunkDict performs cross-image deduplication at build-time and avoids online index lookup, it still increases startup latency by 15.5--39.7\%. 
To investigate this overhead, we measure the number of remote requests during startup and observe a 11.8--44.8\% increase across workloads. 
This increase occurs because deduplication scatters originally contiguous image data across noncontiguous remote regions, fragmenting logical reads into multiple remote requests (\textbf{Problem \#2}). 
Moreover, under expanded prefetching, the fragmented layout can trigger more prefetch requests with large requested ranges, further increasing startup overhead. 
As Figure~\ref{fig:motivation-latency-breakdown} shows, more and larger remote requests increase the frequency and cost of the associated loading stages. 
Among them, \emph{pre-transfer} accounts for more than half of the total cost and thus contributes most to the latency increase. Moreover, the additional data fetched by expanded prefetching can offset the transfer savings from deduplication, leading to a slight increase in \emph{network data transfer} as discussed in the previous observation.

\section{Design Principles and Requirements}
\label{sec:design-principles}
The observations show that deduplication does not necessarily translate into lower startup latency or a smaller storage consumption on local host. We argue that this is because \textit{\textbf{existing deduplication approaches prioritize eliminating duplicate data while overlooking the impact of reuse fan-out and fragmentation on on-demand loading.}} 
Our goal is therefore to preserve cross-image deduplication benefits while minimizing its impact on on-demand loading.

\subsection{Design Principles}
To achieve this goal, we first perform cross-image deduplication at build time to eliminate costly online index lookups from the critical loading path. 
We then adopt two complementary principles, similarity and locality, to control \emph{where} and \emph{how} deduplication occurs, addressing distinct dimensions of remote-access overhead. 
Specifically, similarity confines deduplication to highly similar data regions, limiting cross-blob reuse fan-out.
Locality favors sufficiently long contiguous duplicate sequences to preserve sequential remote accesses and reduce fragmentation.
Neither alone is sufficient. Similarity-aware deduplication may still fragment sequential reads when duplicate chunks are scattered across different physical locations, whereas locality-preserving deduplication may distribute references across many blobs without restricting their sources. 
By jointly controlling reuse scope and continuity, \textsc{SLIDE} limits both reuse fan-out and remote request fragmentation while preserving most deduplication opportunities.

However, these principles cannot fully eliminate the overheads of on-demand loading and introduce a trade-off in deduplication efficiency.
We therefore identify three additional requirements to address residual data and metadata amplification while recovering deferred deduplication benefits.

\textbf{R1: Avoiding data prefetch amplification.}
Although similarity-aware deduplication limits reuse fan-out, a shared blob may still contain chunks referenced by multiple images, while each image uses only a subset.
Expanded prefetching may therefore retrieve chunks not referenced by the current image, increasing data transfers and local storage overhead.
The requirement is to preserve the benefits of expanded prefetching while avoiding unnecessary data transfers.

\textbf{R2: Mitigating metadata read amplification.}
Similarly, after similarity-aware deduplication, an image may still access only a subset of chunks in each shared blob, while Nydus fetches metadata at blob granularity.
This can cause unnecessary metadata transfers and local storage overhead.
The requirement is therefore to enable fine-grained metadata fetching while preserving efficient on-demand loading.

\textbf{R3: Preserving deduplication benefits.}
Locality-aware deduplication leaves short or isolated duplicate sequences uneliminated, reducing deduplication efficiency.
However, preserving remote-access locality is only necessary during remote loading.
Once these duplicate chunks reach the local host, they can be deduplicated without affecting remote-access locality.
The requirement is therefore to recover deferred deduplication benefits without introducing overhead into the critical loading path.

\section{SLIDE Design}
\label{sec:slide-design}
\subsection{Overview}
\label{sec:design-overview}

We present \textsc{SLIDE}, a Similarity- and Locality-aware Image Deduplication Engine for on-demand loading container images. 
At build-time, \textsc{SLIDE} enables cross-image deduplication through similarity-guided clustering and locality-preserving chunk reusing. 
At runtime, it limits data prefetch and metadata amplification caused by blob-granularity metadata fetches. It further asynchronously deduplicates locality-violating duplicate chunks after they are loaded into the local host, recovering deferred storage savings. Together, these mechanisms preserve efficient remote access while reducing the cold-start latency and local storage footprint.

\begin{figure}[t]
    \centering
    \captionsetup{skip=2pt}
    \includegraphics[width=\columnwidth]{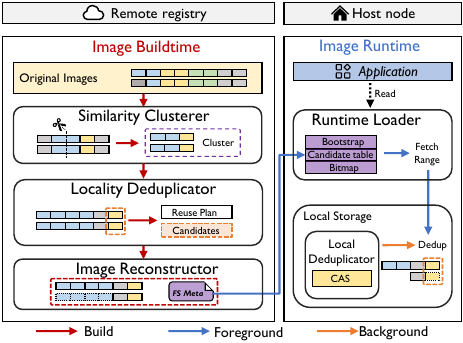}%
    \caption{Overview of \textsc{SLIDE}}
    \label{fig:overview}
    \vspace{-0.1in}
\end{figure}

Figure~\ref{fig:overview} presents an overview of \textsc{SLIDE}, which consists of three build-time components and two runtime components. The first three components operate at build-time in the remote registry, while the last two run on the local host at runtime. 
Table~\ref{tab:component-overview} also shows the problems \textsc{SLIDE} components address.
Specifically, (1) the \emph{Similarity Clusterer} constructs segments from physically contiguous chunks and clusters highly similar segments to constrain the deduplication scope for mitigating reuse fan-out (\S\ref{sec:similarity-cluster}); 
(2) the \emph{Locality Deduplicator} deduplicates long contiguous duplicate sequences while retaining the remaining duplicates as candidates for local host deduplication (\S\ref{sec:locality-deduplicator});
(3) the \emph{Image Reconstructor} applies the reuse plan to rebuild images and generates the reference bitmap, on-demand metadata, and dedup candidate table (\S\ref{sec:image-reconstructor}) for runtime components;
(4) the \emph{Runtime Loader} uses the reference bitmap and on-demand metadata to avoid data and metadata amplification (\S\ref{sec:runtime-loader}); and (5) the \emph{Local Deduplicator} asynchronously deduplicates candidate chunks on the local host without blocking foreground requests (\S\ref{sec:cache-deduplicator}).

\begin{table}[t]
\centering
\small
\caption{SLIDE components and the problems they address.}
\vspace{-0.1in}
\label{tab:component-overview}
\begin{tabular}{m{0.36\linewidth} m{0.56\linewidth}}
\toprule
\textbf{Module / Component} & \textbf{Problem Addressed} \\
\midrule
\textit{Similarity Clusterer} &
Limits the scope of deduplication and reduces cross-image reuse fan-out. \\
\hline

\textit{Locality Deduplicator} &
Preserves contiguous remote access and reduces request fragmentation. \\
\hline

\textit{Image Reconstructor} &
Applies the reuse plan while preserving per-image chunk mappings. \\
\hline

\makecell[l]{\textit{Runtime Loader} \\ (Reference Bitmap)} &
Avoids prefetching chunks not referenced by the current image. \\
\hline

\makecell[l]{\textit{Runtime Loader}: \\ (On-Demand Metadata)} &
Avoids fetching complete metadata for shared blobs. \\
\hline

\textit{Local Deduplicator} &
Reclaims locality-violating duplicates after they reach the local host. \\
\bottomrule
\end{tabular}
\end{table}

\textbf{Deduplication Modes.}
The components above define how \textsc{SLIDE} performs similarity- and locality-aware deduplication, while practical deployment must also determine how deduplication is applied as the image collection evolves. To accommodate both initial image-set construction and subsequent image additions, \textsc{SLIDE} supports two modes: batch and incremental deduplication.

Batch deduplication operates on a user-specified collection of images and performs deduplication across the collection as a whole, producing reconstructed versions of all input images.
Incremental deduplication extends an existing deduplicated image collection without rebuilding prior images. 
When a new image is added, \textsc{SLIDE} reuses the existing clustering and deduplication state and reconstructs only the new image. Existing images and their bootstraps remain unchanged, making data reuse one-way. 
The new image may reference chunks in existing blobs, whereas existing images do not acquire references to blobs introduced by the new image.

These two modes can be used together in practice. Batch deduplication can first establish a deduplicated image collection, after which incremental deduplication continuously incorporates newly added images without rebuilding the existing collection. After a period of accumulation, batch deduplication can be asynchronously re-executed offline to globally reorganize the enlarged image collection and recover additional deduplication opportunities.

\subsection{Similarity Cluster}
\label{sec:similarity-cluster}

\hspace*{1em}\textbf{Segment Construction.}
In Nydus, a blob aggregates multiple chunks into a remote storage object, whose size varies depending on image construction and data organization. This variable size makes blobs unsuitable as fixed-size units for similarity analysis, while individual chunks are too fine-grained, incurring excessive computation and clustering overhead. To balance these limitations, \textsc{SLIDE} introduces logical segments as the unit of similarity analysis.
Segment size trades off similarity resolution against build-time overhead. Smaller segments better isolate similar regions but increase similarity-computation and clustering costs, whereas larger segments reduce these costs but may obscure similarity between regions within otherwise dissimilar blobs. \textsc{SLIDE} therefore uses 64~MB segments by default, keeping the number of segments in multi-terabyte image collections to tens of thousands.
Specifically, \textsc{SLIDE} scans each blob in physical chunk order and partitions consecutive chunks into logical segments of at most 64~MB (Figure~\ref{fig:design-1},\redcircled{1}). These segments are used only for similarity analysis, while subsequent deduplication decisions remain at chunk granularity.

\textbf{Similarity Clustering.}
The Clusterer measures segment similarity as the proportion of shared chunk data relative to the total distinct chunk data across two segments.
For a segment $F_i$, let $D_i=\{h(c)\mid c\in F_i\}$ denote the set of distinct chunk digests in $F_i$, where $h(c)$ is the digest of chunk $c$. Let $w(d)$ denote the size of the chunk corresponding to digest $d$. The Clusterer then computes the weighted Jaccard similarity (Figure~\ref{fig:design-1}, \redcircled{2}):
\[ S(F_i,F_j)= \frac{\sum_{d\in D_i\cap D_j} w(d)} {\sum_{d\in D_i\cup D_j} w(d)}. \]

The Clusterer converts similarity to distance as $\operatorname{Dist}(F_i,F_j)=1-S(F_i,F_j)$ and applies DBSCAN to group highly similar segments into candidate clusters~\cite{DBSCAN}. Given a distance threshold $\epsilon$, two segments from different blobs are considered neighbors if $\operatorname{Dist}(F_i,F_j)\leq\epsilon$. We set DBSCAN's minimum neighborhood size to two, allowing segments with at least one neighbor from another blob to form candidate clusters while treating isolated segments as noise (Figure~\ref{fig:design-1}, \redcircled{3}). Subsequent chunk-level deduplication is restricted to segments within the same cluster, avoiding unnecessary comparisons across dissimilar segments.

To determine $\epsilon$, we evaluate multiple candidates values across different image collections against the maximum deduplication rate achieved by global chunk matching. 
A larger $\epsilon$ allows more segments to be clustered together, increasing deduplication opportunities but also potentially increasing reuse fan-out. Conversely, a smaller $\epsilon$ restricts clustering to more similar segments, reducing reuse fan-out at the cost of fewer deduplication opportunities. Therefore, the Clusterer selects the smallest $\epsilon$ that preserves at least 95\% of the maximum deduplication rate achieved by global chunk matching, balancing deduplication effectiveness and reuse fan-out.

\subsection{Locality Deduplicator}
\label{sec:locality-deduplicator}

\begin{figure}[t]
    \centering
    \captionsetup{skip=2pt}
    \includegraphics[width=\columnwidth]{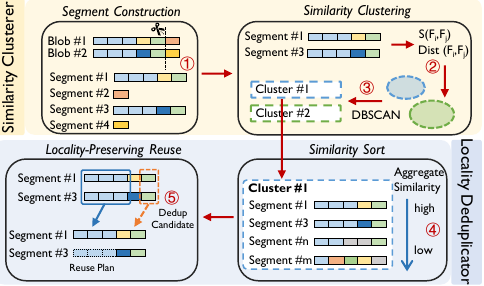}%
    \caption{Similarity Clusterer and Locality Deduplicator.}
    \label{fig:design-1}
    \vspace{-0.05in}
\end{figure}

\hspace*{1em}\textbf{Similarity Sort.}
With first-fit deduplication, the first occurrence of each duplicate chunk becomes its reference, regardless of how reusable chunks are distributed across blobs. 
Consequently, chunks from one segment may reference multiple blobs simply because those blobs were processed earlier, increasing reuse fan-out during on-demand loading. 
To mitigate this issue, the Deduplicator employs similarity sort (Figure~\ref{fig:design-1}, \redcircled{4}), processing segments in descending order of aggregate similarity, defined as the sum of their similarities to other segments within the same cluster. While similarity clustering limits the candidate reference sources, similarity sort further determines which segments should serve as references. Segments with higher aggregate similarity are more likely to contain chunks shared by multiple segments within the cluster. Processing them first encourages subsequent duplicates to reuse common reference sources, concentrating cross-blob references in fewer blobs rather than scattering them according to an arbitrary processing order.

\textbf{Locality-Preserving Reuse.}
To preserve locality, the Deduplicator starts from a pair of chunks with identical digests and extends the match along the physical order of both segments until a mismatch occurs or either segment ends (Figure~\ref{fig:design-1}, \redcircled{5}). The resulting contiguous sequence is recorded as a destination-to-source range mapping in the Reuse Plan (used for reconstructing image after deduplication, detailed in \S\ref{sec:image-reconstructor}) only if its length reaches the configured minimum threshold.
In this work, we measure FUSE-level I/O requests across six AI/ML workloads and observe average request sizes ranging from 65.72 to 84.79~KB. 
Accordingly, \textsc{SLIDE} sets the default minimum reuse length to 128~KB, slightly above these averages. 
For shorter sequences or isolated duplicate chunks, the Deduplicator preserves their original copies and records their mappings in the Dedup Candidate Table. This remaining redundancy can be reclaimed asynchronously after the data reach the local host, allowing build-time deduplication to prioritize remote-access locality.

Here, a natural question is why \textsc{SLIDE} defers only locality-violating duplicates rather than similarity-violating ones. 
There are two reasons. First, locality-violating duplicates are already identified during build-time deduplication, whereas identifying similarity-violating duplicates requires global chunk matching, incurring additional computation and indexing overhead. 
Second, reclaiming locality-violating duplicates saves 1.1\%--6.1\% of the original data volume, whereas similarity-violating duplicates offer only 1.9\%--4.8\% in additional savings (\S\ref{sec:deployment density}). Identifying the latter requires a substantially larger index to capture the limited remaining deduplication opportunities across segments separated by similarity-based clustering.

\subsection{Image Reconstructor}
\label{sec:image-reconstructor}
\begin{figure}[t]
    \centering
    \captionsetup{skip=2pt}
    \includegraphics[width=\columnwidth]{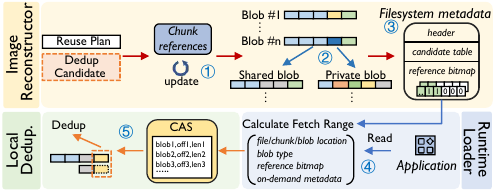}%
    \caption{Image Reconstructor, Runtime Loader and Local Deduplicator.}
    \label{fig:design-2}
    \vspace{-0.1in}
\end{figure}

This component applies the Reuse Plan to reconstruct the original image into a directly runnable \textsc{SLIDE} image, including its bootstrap, data blobs, and blob metadata.
Details can be found in the upper part of Figure~\ref{fig:design-2}.

\textbf{Updating Chunk References.}
The bootstrap describes the image's filesystem structure and maps each file's logical data ranges to chunks in blobs. 
For each chunk mapping in the Reuse Plan, the Image Reconstructor rewrites the corresponding filesystem metadata entry to reference the content-identical source chunk in the source blob (Figure~\ref{fig:design-2}, \bluecircled{1}). 
The rewritten entry uses the same format as a normal chunk reference, allowing the bootstrap to directly encode the reuse relationship without an additional global digest-based index lookup at runtime.
For locality-violating duplicate chunks, the Reconstructor leaves their references unchanged and records their indices in the Dedup Candidate Table. After the corresponding chunks reach the local host, the Runtime Loader uses these entries to trigger background deduplication.

\textbf{Reconstructing Blobs.}
After deduplication, blobs are classified as either shared or private. A shared blob is referenced by multiple images, even if only one chunk is reused across images, whereas a private blob is exclusively referenced by its owning image (Figure~\ref{fig:design-2}, \bluecircled{2}). Since an image may use only a subset of chunks within a shared blob, the Image Reconstructor generates a reference bitmap for each referenced shared blob and stores it in the filesystem metadata. Each bit indicates whether the corresponding chunk is referenced by the current image. This bitmap also guides prefetching, as discussed in \S\ref{sec:runtime-loader}.

In Nydus, blob metadata consists of fixed-size chunk entries organized in physical chunk order, recording information such as compressed offsets and sizes. Nydus fetches the entire blob metadata before accessing individual chunks, potentially retrieving substantial unnecessary metadata for shared blobs. To avoid this overhead, the Image Reconstructor partitions shared blob metadata into fixed-size 64~KB pages while preserving the original chunk order. Since each chunk has a fixed-size metadata entry, its chunk index (i.e., chunk offset) directly determines the corresponding metadata page and the entry's position within that page. The fixed page size further enables direct calculation of the page's physical offset without an additional lookup index.

At runtime, the Runtime Loader fetches only the required metadata pages rather than the entire blob metadata, and can coalesce adjacent page requests to amortize remote access overhead. This reduces metadata amplification while preserving efficient chunk addressing. The filesystem metadata also specifies the metadata-fetch mode for each blob and stores the Dedup Candidate Table (Figure~\ref{fig:design-2}, \bluecircled{3}).

\textbf{Hot-Data Prefetch.}
To improve the efficiency of hot-data prefetching, systems such as Nydus, eStargz, and FlacIO identify startup-accessed data at build-time and lay it out contiguously~\cite{estargz, Nydus, liu2025flacio}. 
Nydus, for example, typically places hot chunks at the beginning of a blob, allowing the runtime to prefetch them with a single contiguous request and thereby reduce remote requests.
Cross-image deduplication, however, can disrupt this optimization. 
In \textsc{SLIDE}, a shared blob may be referenced by multiple images whose hot chunks differ. 
Prefetching a contiguous range from such a shared blob may therefore fetch unnecessary chunks belonging to other images, increasing data transfer and local storage footprint. 
Deduplicating these hot chunks can further scatter an image's hot data across the shared blob and undermine contiguous prefetching.

To preserve image-specific hot-data prefetch locality, the Image Reconstructor places each image's hot chunks in an image-private hot blob, keeps them physically contiguous, and updates the corresponding bootstrap mappings. Since hot chunks account for only 3.3\%--13.0\% of image data~\cite{liu2025flacio,harter2016slacker}, \textsc{SLIDE} defers deduplication for this small subset through recording them in the Dedup Candidate Table while continuing to deduplicate most duplicate chunks at build time under the locality constraint. At container startup, the Runtime Loader can fetch the hot blob with a single request without retrieving unrelated data from other images. Once these chunks reach the local host, the Local Deduplicator asynchronously deduplicates them, recovering the deferred deduplication benefits without affecting the foreground loading path.

\subsection{Runtime Loader}
\label{sec:runtime-loader}

\hspace*{1em}\textbf{Bitmap-Guided Expanded Prefetch.}
When a miss occurs on the local host, on-demand loading typically expands the requested chunk into a prefetch range of contiguous chunks and fetches them with a single remote request. The fetched chunks are stored on the local host, allowing subsequent accesses to be served locally without additional remote requests.

For a private blob, all chunks are referenced by the current image, so the Runtime Loader retains the original expanded-prefetch policy. For a shared blob, however, some chunks within the prefetch range may not be referenced by the current image. Prefetching across such chunks would transfer unnecessary data and cause data amplification. To avoid this overhead, the Runtime Loader starts from the bitmap position corresponding to the requested chunk and expands the prefetch range only while subsequent chunks are also referenced by the current image, i.e., their corresponding bitmap bits are ``1''. Expansion stops at the first chunk whose bit is ``0'', ensuring that each remote request contains only data referenced by the current image (Figure~\ref{fig:design-2}, \bluecircled{4}).

\textbf{On-Demand Metadata Fetch.}
For a shared blob, fetching metadata for all chunks in the blob can cause substantial metadata read amplification. 
Leveraging the on-demand metadata pages generated by the Image Reconstructor, the Runtime Loader can directly compute the location of the metadata page containing a requested chunk from the chunk index.
Therefore, when accessing a chunk in a shared blob, the Loader first checks whether the corresponding metadata page is available on the local host. On a hit, it reads the chunk metadata locally; on a miss, it fetches the required metadata page from the remote registry. To amortize request overhead, the Loader can coalesce adjacent uncached metadata pages into a single request. The reference bitmap guides this coalescing by identifying chunks referenced by the current image, allowing the Loader to extend the request only toward nearby referenced chunks rather than fetching metadata for unrelated chunks. This reduces metadata read amplification while preserving efficient sequential metadata access.

\subsection{Local Deduplicator}
\label{sec:cache-deduplicator}

\hspace*{1em}\textbf{Candidate-Based CAS.}
Both the Locality Deduplicator and Image Reconstructor retain candidate duplicate sequences. Therefore, once they are loaded into the local host, this locality constraint no longer applies, allowing their redundant physical copies to be safely reclaimed in the background.
A straightforward solution is to use a general-purpose Local CAS, which maintains a digest-to-location index for all chunks on the local host and performs deduplication whenever duplicate chunks arrive. 
However, maintaining such a global index incurs substantial lookup, update, and garbage-collection overhead~\cite{debnath2010chunkstash, srinivasan2012idedup}. 
In \textsc{SLIDE}, the build-time stage has already identified the duplicate chunks and records them in the Dedup Candidate Table, allowing the Local Deduplicator to track them with potential deduplication benefits, while introducing less overhead on local index management.

Specifically, the Local Deduplicator performs physical deduplication asynchronously after candidate chunks reach the local host. It maintains a digest-to-location index for candidate chunks and uses it to identify duplicates as they arrive. When a newly arrived candidate chunk matches an existing one, the duplicate pair is placed into a background deduplication queue rather than processed on the foreground loading path (Figure~\ref{fig:design-2}, \bluecircled{5}).
A background worker then eliminates duplicate chunks when they reside on the same reflink-enabled XFS filesystem. It uses reflink to make the duplicates share the same physical extents while preserving their logical file offsets~\cite{XFSFilesystem}. The Runtime Loader can therefore continue accessing them through the existing path without being aware of the underlying physical reusing.

\section{Implementation}
\label{sec:implementation}

We implement \textsc{SLIDE} in userspace on top of Nydus. \textsc{SLIDE} adds or modifies 10.2K LOC, including 2.3K lines for the build-time components and 7.9K lines for the runtime components.
At build-time, we introduce two commands. The \texttt{-blob-dedup} command takes a user-specified collection of Nydus images, performs batch deduplication, and reconstructs all input images. The \texttt{-incremental} command loads existing clustering and deduplication results and processes only newly added images. To support this mode, \textsc{SLIDE} persists segment-to-cluster assignments, cluster-level digest summaries, and deduplication metadata from batch deduplication. New segments are compared against the existing cluster, while previously reconstructed images and their bootstraps remain unchanged.
Both modes reconstruct the bootstrap, blobs, and blob metadata according to the resulting Reuse Plan and push the reconstructed images to the remote registry.

At runtime, we extend the RAFS FUSE read path in \texttt{nydusd} and implement the Runtime Loader to support bitmap-guided expanded prefetching and on-demand metadata fetching. The local host uses SQLite to maintain the content index, which maps candidate chunk digests to their locations~\cite{gaffney2022sqlite}. Once candidate chunks reach the local host, the Local Deduplicator queries this index asynchronously and uses XFS reflink to reuse the same physical extents~\cite{XFSFilesystem}.

\section{Evaluation}
\label{sec:evaluation}
\subsection{Evaluation Setup}
\label{sec:evaluation setup}

\begin{table}[t]
\centering
\caption{Characteristics of the image collections.\textit{ The bootstrap and blob metadata is the average
size.}}
\label{tab:dataset-characteristics}
\vspace{-0.1in}
\renewcommand{\arraystretch}{1.3}
\setlength{\tabcolsep}{1.5pt}
\scriptsize

\begin{tabular}{lcccc>{\raggedright\arraybackslash}m{2.1cm}}
\hline
\textbf{Dataset}
& \textbf{Images}
& \textbf{Data Size}
& \textbf{Bootstrap}
& \textbf{Blob Meta}
& \textbf{Description}
\\
\hline
\noalign{\vskip 2pt}
\hline
AI/ML
& 30
& 494.2 GB
& 399.3 MB
& 2.7 MB
& AI/ML frameworks and GPU runtimes
\\
\hline
SWE-bench~\cite{jimenez2024swe}
& 500
& 71.7 GB
& 60.6 MB
& 0.3 MB
& Repository-level software repair
\\
\hline
TerminalBench~\cite{merrill2026terminal}
& 89
& 39.7 GB
& 13.4 MB
& 0.6 MB
& Terminal and command-line tasks
\\
\hline
NL2Repo~\cite{ding2025nl2repo}
& 103
& 53.1 GB
& 30.3 MB
& 0.3 MB
& Repository-level code generation
\\
\hline
\end{tabular}
\end{table}

 










\hspace*{1em}\textbf{Testbed.}
All experiments are conducted on a server equipped with 24 physical CPU cores, 585~GB of memory, and a 1.7~TB SATA SSD. The server runs Ubuntu 22.04 LTS and containerd v2.1.4, and is connected to a remote image registry deployed using Harbor through a 1~Gbps network with an average round-trip latency of 1.14~ms~\cite{Harbor}. The local host resides on an XFS filesystem with reflink enabled. AI/ML workloads that require GPU acceleration use a single NVIDIA A100-SXM4-80GB GPU.

\textbf{Datasets.}
We use four image collections, AI/ML, SWE-bench, TerminalBench, and NL2Repo~\cite{jimenez2024swe, ding2025nl2repo, merrill2026terminal}, to evaluate the effectiveness of \textsc{SLIDE}. Their scales and storage characteristics are reported in Table~\ref{tab:dataset-characteristics}. The AI/ML collection contains 30 widely used images collected from Docker Hub, AWS Public ECR, NVIDIA NGC, and GHCR. For both ChunkDict and \textsc{SLIDE}, we perform build-time cross-image deduplication over these images and store the resulting images in the remote registry, whereas Local CAS performs runtime deduplication on the local host.

\begin{figure*}[t]
    \centering
    \captionsetup{skip=2pt}
    \includegraphics[width=0.95\textwidth]{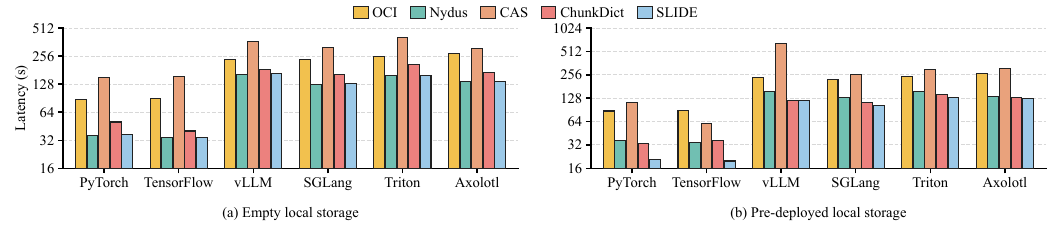}
    \caption{The cold-start latency across six AI/ML workloads under empty local storage and pre-deployed local storage settings.}
    \label{fig:evaluation_latency}
\end{figure*}

\subsection{Startup Latency}
\label{sec:startup latency}

We select six representative workloads from the AI/ML image collection: PyTorch, TensorFlow, vLLM, SGLang, Triton, and Axolotl. We compare OCI, original Nydus, Local CAS, ChunkDict, and \textsc{SLIDE}. Except for OCI, all schemes use the same 4~KB chunk size, expanded-prefetch policy, and local host configuration. We measure end-to-end cold-start latency from container startup until the workload begins model loading. 
Figure~\ref{fig:evaluation_latency} reports the results under an empty local host and after pre-deploying a different version of the same image.

\textbf{Empty Local Storage.}
As shown in Figure~\ref{fig:evaluation_latency}(a), OCI images require the entire image to be pulled locally before startup, resulting in high cold-start latency.
Nydus employs on-demand loading and pulls only the data necessary for startup, reducing cold start latency by 31.6\%--62.1\% compared with OCI images. 
Local CAS even exhibits higher cold-start latency than OCI. This is because its fine-grained chunking triggers numerous local index lookups during on-demand loading, severely slowing down image startup. 
Compared with Nydus, ChunkDict increases cold start latency by 15.5\%--39.7\%. This is because ChunkDict performs cross-image deduplication during the build-time.
Although it eliminates duplicate data, it leads to a fragmented image data layout, thus degrading access locality and increasing remote requests, thereby slowing down image startup. 
In contrast, \textsc{SLIDE} further introduces image similarity clustering and locality preservation during the build-time, maintaining data locality while performing fine-grained deduplication. 
As a result, it reduces cold-start latency by 10.7\%--26.1\% compared with ChunkDict. Meanwhile, its cold-start latency is comparable to that of original Nydus, increasing by at most about 3.3\%.

\textbf{Pre-deployed Local Storage.}
As shown in Figure~\ref{fig:evaluation_latency}(b), when another image version is pre-deployed on the local host, locally available data can be reused to reduce remote transfers and cold-start latency. 
OCI reduces latency by only 0.5\%--4.4\%, while Nydus changes little from the empty local storage case. Although Nydus also supports layer-level reuse, most of its latency reduction comes from on-demand loading, leaving less room for further improvement through pre-deployment.
For these deduplication-enabled schemes, Local CAS incurs relatively high cold-start latency due to local index lookup overhead, despite enabling chunk-level reuse. 
In contrast, ChunkDict reduces cold-start latency by 4.1\%--23.5\% compared with Nydus, showing that chunk-level deduplication can expose more reusable data than layer-level reuse and further reduce remote loading, despite the fragmentation it introduces to on-demand access.
Finally, \textsc{SLIDE} achieves the lowest cold-start latency across all workloads, reducing latency by 7.2\%--42.8\% over Nydus and 1.3\%--45.5\% over ChunkDict. 
These results show that \textsc{SLIDE} preserves remote-access locality during fine-grained deduplication while avoiding the adverse effects introduced by ChunkDict, thereby achieving lower cold-start latency than existing schemes.

\subsection{Startup Latency Breakdown}
\label{sec:performance breakdown}

\begin{figure}[t]
    \centering
    \captionsetup{skip=2pt}
    \includegraphics[width=\columnwidth]{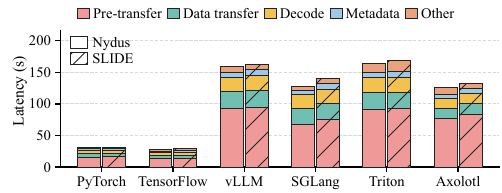}%
    \caption{The cold-start latency and footprints of Nydus and \textsc{SLIDE} with an initially empty local storage.}
    \label{fig:evaluation_breakdown}
    \vspace{-0.1in}
\end{figure}

\begin{figure}[t]
    \centering
    \captionsetup{skip=2pt}
    \includegraphics[width=\columnwidth]{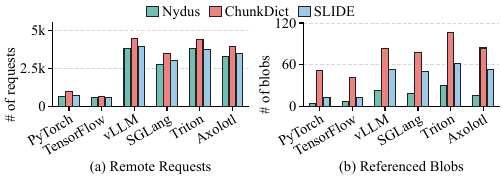}%
    \caption{Remote requests and referenced blob counts during cold start across six AI/ML workloads.}
    \label{fig:evaluation_requests_blobs}
    \vspace{-0.1in}
\end{figure}

\begin{figure*}[t]
    \centering
    \captionsetup{skip=2pt}
    \includegraphics[width=0.95\textwidth]{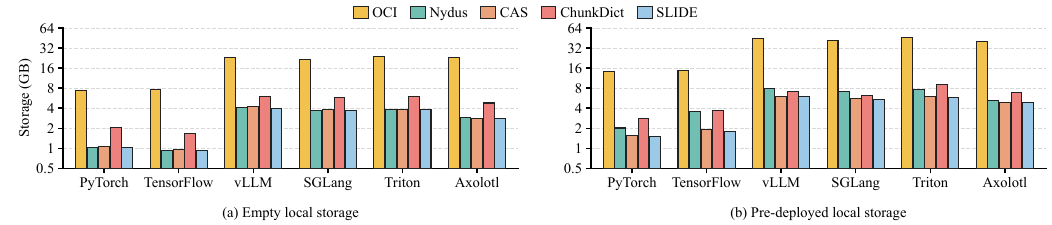}
    \caption{Host storage footprint across six AI/ML workloads under empty local storage and pre-deployed local storage settings.}
    \label{fig:evaluation_storage}
\end{figure*}

To further investigate the results, we analyze the latency breakdown and remote-access behavior of the six workloads under initially empty local storage, while observing similar trends with pre-deployment. Figure~\ref{fig:evaluation_breakdown} breaks cold-start latency into \emph{pre-transfer}, \emph{data transfer}, \emph{decoding}, and \emph{other overhead}. Since these stages may overlap, their sum does not equal the end-to-end latency. Figure~\ref{fig:evaluation_requests_blobs} further reports the number of remote requests and referenced blobs during startup.

\textbf{Loading Overhead.}
As shown in Figure~\ref{fig:evaluation_breakdown}, the \emph{data-transfer} and \emph{decoding} times of \textsc{SLIDE} remain close to those of Nydus. This is because, with initially empty local storage, little duplicated data are available for local reuse, so \textsc{SLIDE} transfers a similar amount of data as Nydus. 
For \emph{pre-transfer} time cost, compared with Nydus, \textsc{SLIDE} increases it by only 1.4\%--11.4\%, as preserving data locality keeps the number of remote fetches close to that of Nydus.
However, its metadata loading time increases by 0.07--2.08 seconds, mainly because it needs to fetch metadata pages for shared blobs on demand, which requires more pulles than Nydus.
In contrast, Figure~\ref{fig:motivation-latency-breakdown} shows that ChunkDict increases \emph{pre-transfer} time by 13.7\%--42.1\% over Nydus, demonstrating that \textsc{SLIDE} substantially mitigates the \emph{pre-transfer} processing overhead caused by fragmented remote requests.

\textbf{Fragmentation.}
As shown in Figure~\ref{fig:evaluation_requests_blobs}(a), ChunkDict issues 11.8\%--44.8\% more remote requests than Nydus, whereas \textsc{SLIDE} issues only 1.4\%--5.9\% more data requests than Nydus. This indicates that \textsc{SLIDE} effectively limits request fragmentation.
Figure~\ref{fig:evaluation_requests_blobs}(b) further shows that ChunkDict references $3.5\times$--$13.0\times$ as many blobs as Nydus, whereas \textsc{SLIDE} reduces this number by 35.9\%--75.0\% compared with ChunkDict. These results demonstrate that \textsc{SLIDE} effectively limits reuse fan-out and remote request fragmentation, preserving efficient on-demand loading.

\begin{figure}[t]
    \centering
    \captionsetup{skip=2pt}
    \includegraphics[width=\columnwidth]{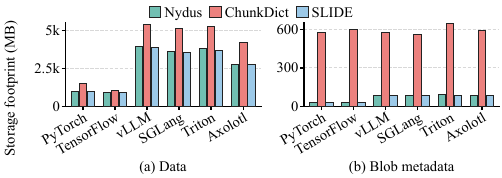}%
    \caption{Data and blob metadata footprints across six AI/ML workloads under the empty storage setting.}
    \label{fig:evaluation_data_metadata}
    \vspace{-0.1in}
\end{figure}

\subsection{Storage Overhead}
For the local storage footprint, Figure~\ref{fig:evaluation_storage} reports the total storage footprint under the empty local host and pre-deployed host settings, while Figure~\ref{fig:evaluation_data_metadata} further decomposes the empty local host footprint into blob data and blob metadata.

\textbf{Storage Footprint.}
As shown in Figure~\ref{fig:evaluation_storage}(a), under the empty setting, no local image data are available for reuse. The storage footprint of \textsc{SLIDE} remains comparable to that of Nydus and is slightly lower by 0.5\%--2.3\%, indicating that cross-image deduplication introduces no additional local storage amplification. Compared with ChunkDict, \textsc{SLIDE} reduces the storage footprint by 32.8\%--50.5\%, mainly benefiting from bitmap-guided prefetching and on-demand metadata fetching.
In Figure~\ref{fig:evaluation_storage}(b), under the pre-deployed setting, \textsc{SLIDE} reduces the storage footprint by 23.7\%--49.8\% over Nydus on five workloads and by 7.2\% on Axolotl. 
Although ChunkDict also performs build-time deduplication, its fragmented data layout causes data and metadata read amplification, which offsets the storage savings from deduplication and causes a larger storage footprint than Nydus. Compared with ChunkDict, \textsc{SLIDE} reduces the storage footprint by 12.9\%--50.7\%.
Meanwhile, \textsc{SLIDE} adopts a similarity- and locality-aware data layout, enabling different images to reference the same contiguous region of duplicate data. Unlike CAS, which does not alter the data layout, this layout better supports expanded prefetching. Its storage footprint is therefore comparable to that of CAS: it is 0.5\% higher on vLLM but lower on the other five workloads, with a maximum reduction of 6.2\%.

\textbf{Data and Metadata.}
As shown in Figure~\ref{fig:evaluation_data_metadata}, under the empty setting, the data footprint of \textsc{SLIDE} remains comparable to that of Nydus and is 0.4\%--2.2\% lower. Its metadata footprint also remains comparable: it increases by 7.2\% on PyTorch and by only 0.3\% on SGLang, while decreasing by 1.8\%--7.5\% on the other four workloads.
Compared with ChunkDict, the benefits of \textsc{SLIDE} are more pronounced. It reduces the data footprint by 15.1\%--34.8\% and the metadata footprint by 85.3\%--95.2\%. The former comes from using the reference bitmap to constrain expanded prefetch, while the latter comes from fetching only the metadata pages that are actually accessed, rather than loading complete blob metadata for every shared blob.

\subsection{Deduplication Effectiveness}
\label{sec:deployment density}
\begin{table}[t]
\centering
\caption{Deduplication results for four image collections}
\label{tab:dedup-results-table}
\vspace{-0.1in}
\renewcommand{\arraystretch}{1.12}
\setlength{\tabcolsep}{4pt}
\footnotesize

\begin{tabular*}{\columnwidth}{@{\extracolsep{\fill}}lccccc@{}}
\toprule
\multirow{2}{*}{Dataset} & Dedup. & Max. & Candi. & Candi. &  Avg. build\\
        & rate   & dedup. & dedup.  & chunks  & (s/image)  \\
\midrule
AI/ML         & 39.0\% & 42.4\% & 1.1\% & 1.2\% & 240.00\\
SWE-bench     & 66.9\% & 71.7\% & 6.1\% & 4.2\% & 12.24\\
TerminalBench & 44.8\% & 46.7\% & 2.4\% & 2.8\% & 11.46\\
NL2Repo       & 40.4\% & 42.7\% & 5.0\% & 3.2\% & 4.66\\
\bottomrule
\end{tabular*}
\end{table}

\begin{figure}[t]
    \centering
    \captionsetup{skip=2pt}
    \includegraphics[width=\columnwidth]{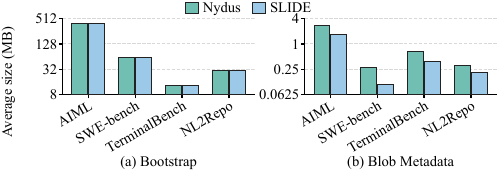}%
    \caption{Average bootstrap and blob metadata sizes for Nydus and \textsc{SLIDE} across four image collections.}
    \label{fig:evaluation_metadata_reduction}
    \vspace{-0.1in}
\end{figure}

We use four image collections, including AI/ML, SWE-bench, TerminalBench, and NL2Repo~\cite{jimenez2024swe, merrill2026terminal, ding2025nl2repo}, to evaluate the deduplication effectiveness and image deployment density of \textsc{SLIDE}. 
For each collection, we sequentially launch containers from all images and fetch the complete image data to the host node. 
Table~\ref{tab:dedup-results-table} summarizes, the deduplication rate, the theoretical maximum deduplication rate, the additional percentage-point gain achievable by deduplicating candidate chunks,  the fraction of candidate chunks among the remaining chunks and average build time per image. 
Figure~\ref{fig:evaluation_metadata_reduction} compares the average bootstrap and blob metadata sizes of Nydus and \textsc{SLIDE} across the four image collections.

\textbf{Deduplication Benefits in Storage Saving.}
As shown in Table~\ref{tab:dedup-results-table}, \textsc{SLIDE} reduces the data volume of the four image collections by 39.0\%--66.9\%, approaching the theoretical maximum. Within these overall deduplication gains, candidate chunks retained to preserve locality account for only 1.2\%--4.2\% of the remaining chunks and contribute 1.1\%--6.1\% to the total deduplication rate once reclaimed locally. This also indicates that similarity-violating duplicates account for only 1.9\%--4.8\%, slightly less than locality-violating duplicates. 
Given a fixed storage capacity, \textsc{SLIDE} increases the theoretical image deployment density to $1.64\times$--$3.02\times$ its original level. These results show that \textsc{SLIDE} preserves most deduplication benefits while maintaining remote data locality, and requires tracking only a small fraction of candidate chunks, thereby reducing local-index maintenance and garbage collection overhead.

\textbf{Metadata Overhead.}
In Figure~\ref{fig:evaluation_metadata_reduction}(a), the average bootstrap size of \textsc{SLIDE} differs from Nydus by at most 2.05\%. Although \textsc{SLIDE} adds reference bitmaps and candidate table, rewriting chunk mappings removes redundant mapping entries, offsetting their metadata overhead.
Figure~\ref{fig:evaluation_metadata_reduction}(b) shows that \textsc{SLIDE} reduces the average blob-metadata size by 34.6\%--60.1\%. Because blob metadata contains one entry per physical chunk, eliminating duplicate chunks also removes their metadata entries. Across the four image collections, \textsc{SLIDE} reduces the number of physical chunks by 35.4\%--61.0\%, leading to a comparable metadata reduction. These results show that \textsc{SLIDE}'s auxiliary metadata does not introduce additional metadata expansion.

\textbf{Build Overhead.}
As shown in Table~\ref{tab:dedup-results-table} , the average build time per image ranges from 4.66~s to 240.00~s across the four image collections. However, container images follow the build-once, use-many principle.
Therefore, the build-time overhead is a one-time offline cost. We consider this build-time overhead reasonable and acceptable in practice.

\begin{figure}[t]
    \centering
    \captionsetup{skip=2pt}
    \includegraphics[width=\columnwidth]{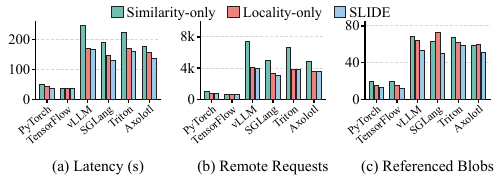}%
    \caption{Ablation study of \textsc{SLIDE} on cold-start latency, remote requests, and referenced blobs across six AI/ML workloads.}
    \label{fig:evaluation_ablation}
    \vspace{-0.1in}
\end{figure}

\textbf{Ablation Evaluation}
Figure~\ref{fig:evaluation_ablation} compares the performance of \textsc{SLIDE} when the Similarity Cluster and Locality Deduplicator are enabled individually.
Compared with these two configurations, \textsc{SLIDE} reduces startup latency by 6.6\%--32.6\% and 0.7\%--11.6\%, respectively, across the six workloads, with fewer remote requests and fewer blobs referenced by the images.
These results show that combining similarity clustering and locality preservation further reduces remote data requests and cold-start latency compared with using either strategy alone.

\begin{figure}[t]
    \centering
    \captionsetup{skip=2pt}
    \includegraphics[width=\columnwidth]{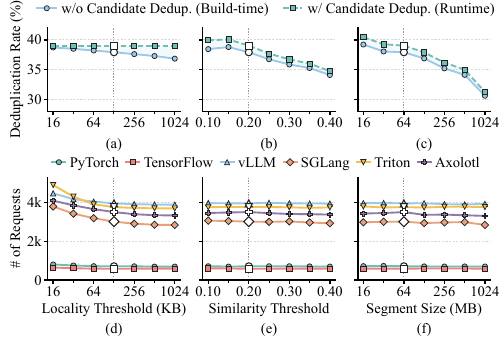}%
    \caption{Sensitivity of deduplication rate and remote requests to locality threshold, similarity threshold, and segment size on the AI/ML image collection. Hollow markers indicate the default configurations.}
    \label{fig:evaluation_sensitivity}
    \vspace{-0.1in}
\end{figure}

\subsection{Sensitive Analysis}

Finally, on the AI/ML image collection, we vary the similarity threshold and segment size in the Similarity Cluster from 0.10 to 0.40 and from 16~MiB to 1024~MiB, respectively, and the locality threshold in the Locality Deduplicator from 16~KiB to 1024~KiB.
We evaluate their effects on the deduplication rate and the number of remote requests.
Hollow markers in Figure~\ref{fig:evaluation_sensitivity} indicate the default configurations.

\textbf{Locality Threshold.}
First, as shown in Figure~\ref{fig:evaluation_sensitivity}(a) and (d), increasing the locality threshold from 16~KiB to 128~KiB reduces the build-time deduplication rate by only 0.80 percentage points while reducing remote requests by 9.5\%--23.2\%.
Further increases continue to reduce the deduplication rate, while the number of remote requests remains largely unchanged.
Therefore, a locality threshold of 128~KiB reduces remote requests at the cost of a small loss in build-time deduplication.

\textbf{Similarity Threshold.}
Next, as shown in Figure~\ref{fig:evaluation_sensitivity}(b) and (e), a similarity threshold of 0.10 yields a build-time deduplication rate only 0.53 percentage points higher than that at 0.20, while the number of remote requests remains largely unchanged.
Lowering the threshold allows more segments to be grouped into the same cluster, increasing build-time overhead and scattering an image's data references across more blobs (Figure~\ref{fig:evaluation_ablation}(c)).
Therefore, using 0.20 preserves a deduplication rate close to that achieved with a lower threshold while reducing the number of blobs referenced by an image.

\textbf{Segment Size.}
Finally, as shown in Figure~\ref{fig:evaluation_sensitivity}(c) and (f), using 16~MiB segments increases the build-time deduplication rate by only 1.30 percentage points compared with 64~MiB segments, while the number of remote requests remains largely unchanged.
Smaller segments increase the overhead of similarity clustering, whereas larger segments reduce the deduplication rate.
Therefore, using 64~MiB can maintain a relatively high deduplication rate while reducing build-time overhead.

\section{Conclusion}

This paper presents \textsc{SLIDE}, a similarity- and locality-aware cross-image deduplication engine for on-demand loading images. \textsc{SLIDE} preserves locality while reducing redundant data, and mitigates data and metadata amplification through bitmap-guided prefetching and on-demand metadata. Our evaluation shows that \textsc{SLIDE} reduces cold-start latency and storage footprint while improving image deployment density.

\bibliographystyle{plain}
\bibliography{ref}

\end{document}